\documentclass[a4paper,11pt]{article}
\usepackage{jheppub}
\usepackage{booktabs}
\usepackage{tikz}
\usetikzlibrary{decorations.markings,decorations.pathmorphing,arrows.meta}

\newcommand{\re}{\operatorname{Re}}
\newcommand{\im}{\operatorname{Im}}
\newcommand{\Res}{\operatorname*{Res}}
\newcommand{\JNR}{\mathcal{J}_{\rm NR}}
\newcommand{\JR}{\mathcal{J}_{\rm R}}
\newcommand{\ANR}{A_{\rm NR}}
\newcommand{\AR}{A_{\rm R}}
\newcommand{\Ht}{\widetilde{H}}
\newcommand{\Kt}{\widetilde{K}}
\newcommand{\Gt}{\widetilde{G}}
\newcommand{\xit}{\widetilde{\xi}}

\title{\boldmath Celestial Veneziano Amplitudes}

\author{Pongwit Srisangyingcharoen}
\affiliation{The Institute for Fundamental Study,\\
Naresuan University, Phisanulok, Thailand}

\emailAdd{pongwits@nu.ac.th}

\abstract{We study the celestial counterpart of the four-point Veneziano amplitude, obtained by Mellin transforming the energies of the external massless particles. Conformal covariance and momentum conservation reduce the celestial amplitude to a single function of the real cross-ratio, which in each scattering channel is the Mellin transform of the amplitude at fixed scattering angle with respect to the squared centre-of-mass energy. Only two such energy integrals arise: a non-resonant one for the $u$-channel, and a resonant one for the $s$- and $t$-channels. We show that both are meromorphic functions of the net conformal dimension, whose simple poles are dictated by the low-energy expansion of the amplitude. In the ultraviolet, the exponential softness characteristic of string amplitudes excludes any further singularities. As a result, the celestial Veneziano amplitude is finite on the principal series. For large conformal dimension, we evaluate the integrals using a saddle-point approximation, which is governed by the Gross--Mende saddle. Finally, we derive exact representations of both integrals as convergent sums over the poles of the amplitude, weighted by incomplete gamma functions. These representations hold for arbitrary complex conformal dimensions and make the pole structure of the celestial amplitude manifest.}

\begin{document}
\maketitle
\flushbottom

% ===========================================================================
\section{Introduction}
\label{sec:intro}
% ===========================================================================

Celestial holography proposes that quantum gravity in four-dimensional asymptotically flat spacetimes admits a dual description in terms of a conformal field theory living on the celestial sphere at null infinity~\cite{deBoer:2003vf,Cheung:2016iub,Pasterski:2016qvg}. The proposal rests on two observations. The first is that the Lorentz group acts on the celestial sphere as its group of global conformal transformations, $SL(2,\mathbb{C})$. The second is that soft theorems for gauge bosons and gravitons can be recast as Ward identities of infinite-dimensional asymptotic symmetries, which include a local extension of the global conformal group~\cite{Strominger:2013jfa,He:2014laa,Kapec:2014opa,Strominger:2017zoo}. We refer to refs.~\cite{Pasterski:2021rjz,Raclariu:2021zjz,Pasterski:2021raf,McLoughlin:2022ljp} for reviews of the subject.

The natural observables in this framework are celestial amplitudes, obtained by expressing scattering amplitudes in a basis of boost eigenstates rather than of momentum eigenstates~\cite{Pasterski:2016qvg,Pasterski:2017kqt}. For massless particles the change of basis is a Mellin transform with respect to the energies of the external particles, and the resulting amplitudes transform under Lorentz transformations as correlation functions of quasi-primary operators on the celestial sphere, labelled by their positions and by their conformal dimensions $\Delta_j$~\cite{Pasterski:2017ylz}. Celestial amplitudes have been computed for tree-level gluon scattering~\cite{Pasterski:2017ylz,Schreiber:2017jsr}, and four-point celestial amplitudes have been decomposed into conformal partial waves~\cite{Lam:2017ofc,Nandan:2019jas,Atanasov:2021cje}.

A distinctive feature of celestial amplitudes is that the Mellin transform integrates over all energies, so that celestial amplitudes are simultaneously sensitive to the behaviour of the bulk amplitude at low and at high energies. As emphasised in ref.~\cite{Arkani-Hamed:2020gyp}, this sensitivity is encoded in the analytic structure of the celestial amplitude as a function of the net conformal dimension $\sum_j\Delta_j$. The terms of the low-energy expansion of the amplitude produce poles at specific values of $\sum_j\Delta_j$, whereas the high-energy behaviour of the amplitude determines its analyticity elsewhere. A related consequence is that celestial amplitudes can be infrared divergent on the principal series $\Delta_j\in1+i\mathbb{R}$, where the conformal primary wavefunctions form a complete basis~\cite{Pasterski:2017kqt}. In particular, this happens in the presence of massless exchanges, in which case the celestial amplitude must be defined by analytic continuation in the conformal dimensions.

String theory offers a natural laboratory for these questions. String amplitudes are ultraviolet finite and exponentially soft at high energies and fixed scattering angle~\cite{Gross:1987kza,Gross:1987ar,Gross:1989ge}. They contain an infinite tower of resonances, and their low-energy expansions are known in closed form in terms of Riemann zeta values.

Beyond these dynamical properties, string amplitudes obey a remarkably rich web of structural relations. The well-known example is the Kawai--Lewellen--Tye (KLT) relation, which expresses tree-level closed-string amplitudes as sums of products of open-string amplitudes~\cite{Kawai:1985xq} and, in the field-theory limit, anticipates the double-copy relation between gravity and gauge theory~\cite{Bern:2008qj}. Monodromy relations among colour-ordered open-string amplitudes, which follow from contour deformations along the boundary of the disk, reduce the number of independent amplitudes and reproduce the Bern--Carrasco--Johansson relations as $\alpha'\to0$~\cite{BjerrumBohr:2009rd,Stieberger:2009hq,BjerrumBohr:2010hn}. Together with the construction of $n$-point disk amplitudes in terms of a basis of generalised Euler integrals~\cite{Mafra:2011nv,Mafra:2011nw}, these relations have uncovered deep connections between string amplitudes, multiple zeta values and single-valued periods~\cite{Schlotterer:2012ny,Stieberger:2013wea,Brown:2018omk}, and have been reformulated in terms of twisted de Rham theory and intersection numbers~\cite{Mizera:2016jhj,Mizera:2017cqs}. Disk amplitudes involving both open and closed strings, which describe for instance the scattering of closed strings off D-branes~\cite{Garousi:1996ad,Hashimoto:1996bf}, can likewise be reduced to pure open-string amplitudes~\cite{Stieberger:2009hq,Stieberger:2015vya}, and closed-string amplitudes can in turn be related to such mixed amplitudes~\cite{Yuenyong:2024ebe}. On-shell methods have also been extended to string theory. Britto--Cachazo--Feng--Witten (BCFW) recursion~\cite{Britto:2005fq} applies to string amplitudes owing to their soft behaviour under large complex momentum shifts~\cite{Boels:2010bv,Cheung:2010vn}, and general on-shell recursion relations have been derived for tree-level open- and closed-string amplitudes~\cite{Srisangyingcharoen:2024qyx,Srisangyingcharoen:2024zko}. More recently, the uniqueness of string amplitudes has been revisited from a bootstrap perspective, in which minimal assumptions on the high-energy behaviour, factorisation and spectrum single out the Veneziano amplitude and its variants~\cite{Cheung:2022mkw,Arkani-Hamed:2023jwn,Cheung:2025tbr,Remmen:2026zmd,Srisangyingcharoen:2026yql}.

Celestial amplitudes of strings were first considered in ref.~\cite{Stieberger:2018edy}, in the context of gluon and graviton scattering in superstring theory, and celestial open- and closed-string amplitudes at one loop were formulated in refs.~\cite{Donnay:2023kvm,CanazasGaray:2025xlh}. In this paper we focus on the simplest string amplitude, the four-point Veneziano amplitude~\cite{Veneziano:1968yb}, and carry out a detailed analysis of its celestial counterpart. Our aim is to understand, in an explicit and fully controlled example, how the defining features of string amplitudes, namely their resonances, their low-energy expansion and their softness at high energies, are reflected in the celestial basis.

The paper is organised as follows. In section~\ref{sec:prelim} we review the construction of celestial amplitudes and the properties of the Veneziano amplitude that are relevant for this work. In section~\ref{sec:celestialVeneziano} we evaluate the celestial Veneziano amplitude and reduce it to the two energy integrals. Their analytic structure is derived from the low-energy expansion in section~\ref{sec:poles}, and their large-$\alpha$ behaviour is obtained in section~\ref{sec:saddle}. In section~\ref{sec:residues} we derive the exact residue representations, and in section~\ref{sec:conclusions} we summarise our results and discuss future directions. Technical details on the asymptotics of the integrands and on the Stieltjes transform are collected in appendices~\ref{app:asymptotics} and~\ref{app:stieltjes}.

% ===========================================================================
\section{Preliminaries}
\label{sec:prelim}
% ===========================================================================

\subsection{Celestial amplitudes}
\label{sec:celestial}

We consider the scattering of massless particles in four-dimensional Minkowski space with mostly-plus signature. Following refs.~\cite{Pasterski:2016qvg,Pasterski:2017kqt,Pasterski:2017ylz}, the four-momentum of the $j$-th external particle is parametrised as
\begin{equation}
    p_j^{\mu} = \epsilon_j\, \omega_j\, q_j^{\mu}, \qquad
    q_j^{\mu}=\bigl(1+|z_j|^2,\, z_j+\bar{z}_j,\, -i(z_j-\bar{z}_j),\, 1-|z_j|^2\bigr),
    \label{eq:param}
\end{equation}
where $\omega_j>0$ is the frequency, $q_j^\mu$ is a null vector pointing towards the point $(z_j,\bar z_j)$ of the celestial sphere, and $\epsilon_j=+1$ $(-1)$ for an outgoing (incoming) particle. Since $q_i\cdot q_j=-2|z_{ij}|^2$, with $z_{ij}\equiv z_i-z_j$, the Mandelstam invariants take the simple form
\begin{equation}
    s_{ij}\equiv-(p_i+p_j)^2=4\epsilon_i\epsilon_j\,\omega_i\omega_j\, |z_{ij}|^2 .
    \label{eq:sij}
\end{equation}

Celestial amplitudes are obtained by Mellin transforming momentum-space amplitudes with respect to the frequencies of the external particles~\cite{Pasterski:2016qvg,Pasterski:2017kqt,Pasterski:2017ylz}. For $n$ massless particles,
\begin{equation}
    \mathcal{A}_n(\Delta_j,z_j,\bar{z}_j)= \int_{0}^{\infty} \prod_{j=1}^{n}d\omega_j \, \omega_j^{\Delta_j-1}\,
    A_n(\omega_j,z_j,\bar{z}_j)\,\delta^{(4)}\Bigl(\sum_{i=1}^n p_i\Bigr),
    \label{eq:Mellin}
\end{equation}
where $A_n$ denotes the momentum-space amplitude stripped of the momentum-conserving delta function. The Mellin transform maps plane waves to conformal primary wavefunctions of dimension $\Delta_j$; a complete basis of normalisable wavefunctions is obtained for $\Delta_j$ on the principal series, $\Delta_j=1+i\lambda_j$ with $\lambda_j\in\mathbb{R}$~\cite{Pasterski:2017kqt}. Under a global conformal transformation of the celestial sphere,
\begin{align}
    z_j \to \frac{az_j+b}{cz_j+d}, \qquad \bar{z}_j \to \frac{\bar{a} \bar{z}_j + \bar{b}}{\bar{c} \bar{z}_j + \bar{d}}, \qquad ad-bc=1,
    \label{eq:globalcon}
\end{align}
which is induced by a Lorentz transformation of the bulk momenta, the celestial amplitude transforms as a correlation function of quasi-primary operators~\cite{Pasterski:2017ylz},
\begin{align}
    \mathcal{A}_n\!\left(\Delta_j,
    \frac{a z_j + b}{c z_j + d},
    \frac{\bar{a} \bar{z}_j + \bar{b}}{\bar{c} \bar{z}_j + \bar{d}}\right)
    = \prod_{j=1}^{n} (c z_j + d)^{\Delta_j + J_j}(\bar{c} \bar{z}_j + \bar{d})^{\Delta_j - J_j}\;
    \mathcal{A}_n(\Delta_j, z_j, \bar{z}_j),
    \label{eq:covariance}
\end{align}
where $J_j$ is the helicity of the $j$-th particle. In this paper all external particles are scalars, $J_j=0$, so that the transformation factor reduces to $\prod_j|cz_j+d|^{2\Delta_j}$. Beyond the standard Mellin transform over the energy variables,
alternative integral representations of celestial amplitudes have
also been explored. Recently, a Mellin-like transformation acting
directly on the celestial coordinates $(z_i,\bar z_i)$ was introduced for celestial massless amplitudes \cite{Yuenyong:2026wnv}.

\subsection{The Veneziano amplitude}
\label{sec:veneziano}

The object of this work is the four-point Veneziano amplitude~\cite{Veneziano:1968yb}
\begin{equation}
    A(s,t)=\frac{\Gamma(-s)\,\Gamma(-t)}{\Gamma(-s-t)},
    \label{eq:veneziano}
\end{equation}
with $s=s_{12}=-(p_1+p_2)^2$, $t=s_{23}=-(p_2+p_3)^2$ and $u=s_{13}=-s-t$. We work in units in which $\alpha'=1$. Three properties of~\eqref{eq:veneziano} will play a central role below (see e.g.~\cite{Green:1987sp,Polchinski:1998rq}).

The first is its resonance structure. The amplitude has simple poles at $s=n$ and $t=n$, with $n=0,1,2,\ldots$, corresponding to the exchange of a massless state and of an infinite tower of massive resonances. The residue at level $n$ is a polynomial of degree $n$ in the other Mandelstam variable, so that states of spin up to $n$ are exchanged.

The second is its low-energy expansion. Expanding around $s=t=0$, one finds
\begin{equation}
    A(s,t)=\frac{u}{st}-\zeta(2)\,u+\zeta(3)\,u^2+\mathcal{O}(\alpha'^{3}),
    \label{eq:lowenergy}
\end{equation}
that is, a massless exchange followed by an infinite series of local contact terms whose coefficients are given by (products of) Riemann zeta values.\footnote{Equivalently, $A(s,t)=\frac{u}{st}\,F(s,t)$, where $F(s,t)=\Gamma(1-s)\Gamma(1-t)/\Gamma(1-s-t)$ is the Veneziano form factor familiar from the four-gluon open superstring amplitude~\cite{Green:1987sp}.}

The third is its behaviour at high energies. At fixed scattering angle and away from the poles, the amplitude is exponentially suppressed,
\begin{equation}
    A(s,t)\sim \exp\bigl[-\bigl(s\ln|s|+t\ln|t|+u\ln|u|\bigr)\bigr],
    \label{eq:GM}
\end{equation}
as first found by Gross and Mende~\cite{Gross:1987kza,Gross:1987ar} (see~\cite{Gross:1989ge} for the open string). This exponential softness is a hallmark of string theory, in contrast with the power-law behaviour typical of quantum field theory. In fact, it was showed in~\cite{Cheung:2025tbr} that the Veneziano amplitude follows naturally from just two assumptions: ultrasoft from high-energy behaviour and a minimal set of zeros along the Regge trajectories. The same holds for fermionic Veneziano amplitudes~\cite{Srisangyingcharoen:2026yql}.

% ===========================================================================
\section{The celestial Veneziano amplitude}
\label{sec:celestialVeneziano}
% ===========================================================================

In this section we evaluate the Mellin transform~\eqref{eq:Mellin} of the Veneziano amplitude~\eqref{eq:veneziano}. Conformal covariance fixes the dependence on the celestial coordinates up to a function of the cross-ratio, and momentum conservation localises the four frequency integrals to a single integral over the centre-of-mass energy. The result is expressed in terms of two universal energy integrals, eqs.~\eqref{eq:JNR} and~\eqref{eq:JR}, whose properties are the subject of the remainder of the paper.

\subsection{Momentum conservation and scattering channels}
\label{sec:momcons}

It is convenient to use light-cone coordinates for the momenta~\eqref{eq:param},
\begin{equation}
    p_i^+\equiv p_i^0+p_i^3=2v_i, \qquad p_i^-\equiv p_i^0-p_i^3=2v_i|z_i|^2, \qquad
    p_i^1\pm ip_i^2=2v_i\,z_i \ \text{or}\ 2v_i\,\bar{z}_i ,
\end{equation}
where $v_i\equiv\epsilon_i\omega_i$. Taking into account the Jacobians of these changes of variables, the momentum-conserving delta function becomes
\begin{equation}
    \delta^{(4)}\Bigl(\sum_i p_i\Bigr)=\frac{1}{8}\,\delta\Bigl(\sum_i v_i\Bigr)\,\delta\Bigl(\sum_i v_i|z_i|^2\Bigr)\,\delta^{(2)}\Bigl(\sum_iv_iz_i\Bigr),
    \label{eq:delta4}
\end{equation}
with $\delta^{(2)}(w)\equiv\delta(\re w)\,\delta(\im w)$.

To exhibit the kinematic support of~\eqref{eq:delta4}, we use the $SL(2,\mathbb{C})$ symmetry to place three of the points at $z_1=0$, $z_3=1$ and $z_4=L\in\mathbb{R}$, with $L>1$. The imaginary part of the constraint $\sum_iv_iz_i=0$ then reads $v_2\im z_2=0$, so that $z_2\equiv x$ must be real. Momentum conservation forces the four points to lie on a common circle of the celestial sphere. The remaining three constraints are linear in $v_1,v_2,v_3$ and are solved by
\begin{equation}
    v_1=-v_4\frac{(L-1)(L-x)}{x}, \qquad
    v_2=-v_4\frac{L(L-1)}{x(x-1)}, \qquad
    v_3=v_4\frac{L(L-x)}{x-1}.
    \label{eq:vsol}
\end{equation}
Since $\epsilon_i=\operatorname{sgn}v_i$, the position $x$ of the second particle determines which particles are incoming and which are outgoing. The resulting scattering channels are listed in table~\ref{tab:channels}. Note that the regions $x<0$ and $x>L$ describe the same channel. On the celestial circle they form a single arc between $z_4=L$ and $z_1=0$ passing through infinity.

\begin{table}[t]
\centering
\begin{tabular}{cccc}
\toprule
Region & Process & Channel & Squared c.m.\ energy \\
\midrule
$x<0$ or $x>L$  & $14\to23$ & $t$-channel & $s_{14}=s_{23}=t$ \\
$0<x<1$ & $13\to24$ & $u$-channel & $s_{13}=s_{24}=u$ \\
$1<x<L$ & $12\to34$ & $s$-channel & $s_{12}=s_{34}=s$ \\
\bottomrule
\end{tabular}
\caption{Scattering channels in the frame $z_1=0$, $z_2=x$, $z_3=1$, $z_4=L$ with $L>1$. Processes related by exchanging incoming and outgoing particles (e.g.\ $34\to12$) correspond to the same region.}
\label{tab:channels}
\end{table}

\subsection{Conformal covariance}
\label{sec:covariance}

Rather than performing the Mellin integrals for generic positions $z_i$, we exploit the covariance~\eqref{eq:covariance}. We write
\begin{equation}
    \mathcal{A}_4(\Delta_j,z_i,\bar{z}_i)=P(z_i,\bar{z}_i)\;\mathcal{G}(r,\bar r),
    \label{eq:PG}
\end{equation}
where $P$ carries the transformation factors as in~\eqref{eq:covariance} and $\mathcal{G}$ is conformally invariant, and hence a function of the cross-ratio
\begin{equation}
    r=\frac{z_{12}\, z_{34}}{z_{13}\, z_{24}}
    \label{eq:crossratio}
\end{equation}
only. With the ansatz $P=\prod_{i<j}|z_{ij}|^{\kappa_{ij}}$ and $z_{ij}\to z_{ij}/[(cz_i+d)(cz_j+d)]$ under~\eqref{eq:globalcon}, one finds
\begin{equation}
    P(z'_i,\bar{z}'_i)=\prod_{i=1}^4 |cz_i+d|^{-\sum_{j\neq i}\kappa_{ij}}\; P(z_i,\bar{z}_i),
\end{equation}
so that~\eqref{eq:covariance} with $J_j=0$ requires $\sum_{j\neq i}\kappa_{ij}=-2\Delta_i$ for $i=1,\ldots,4$. These four conditions determine the six exponents $\kappa_{ij}$ up to two free parameters, which amount to multiplying $P$ by powers of $|r|$ and $|1-r|$ and can therefore be absorbed into $\mathcal{G}$. We choose the standard form
\begin{equation}
    P(z_i,\bar{z}_i)=\frac{1}{|z_{12}|^{\Delta_1+\Delta_2}\,|z_{34}|^{\Delta_3+\Delta_4}}
    \left| \frac{z_{24}}{z_{14}}\right|^{\Delta_1-\Delta_2}\left| \frac{z_{14}}{z_{13}}\right|^{\Delta_3-\Delta_4}.
    \label{eq:prefactor}
\end{equation}
It is not hard to check that $P(z_i,\bar{z}_i)$ transforms covariantly as we desire.

Since $\mathcal{G}$ is invariant, it can be evaluated in any conformal frame. We choose
\begin{equation}
    z_1=0, \qquad z_3=1, \qquad z_4=L\to\infty,
    \label{eq:frame}
\end{equation}
with $z_2$ unfixed, so that $r\to z_2$ and $P\to L^{-2\Delta_4}|z_2|^{-\Delta_1-\Delta_2}$. Hence
\begin{equation}
    \mathcal{G}(r,\bar r)=\lim_{L\rightarrow \infty} |z_2|^{\Delta_{1}+\Delta_2}\,L^{2\Delta_4}\,\mathcal{A}_4\big|_{\text{chosen frame}}, \qquad z_2=r.
    \label{eq:Gframe}
\end{equation}

\subsection{Evaluating the Mellin integrals}
\label{sec:mellin}

In the frame~\eqref{eq:frame}, the delta function~\eqref{eq:delta4} can be used to perform the integrals over $\omega_1$, $\omega_2$ and $\omega_3$. The imaginary part of $\sum_iv_iz_i$ gives $\delta(v_2\im z_2)=\delta(\im z_2)/\omega_2$, while the remaining three constraints have Jacobian $|x(x-1)|$, so that
\begin{equation}
    \delta^{(4)}\Bigl(\sum_i p_i\Bigr)=\frac{\delta(\im z_2)}{8\,\omega_2\,|x(x-1)|}\prod_{i=1}^3\delta(\omega_i-\omega^*_i),
    \label{eq:deltasol}
\end{equation}
where $x\equiv\re z_2$ and, from~\eqref{eq:vsol},
\begin{equation}
    \omega^*_1=-\epsilon_1\epsilon_4\,\omega_4 \frac{(L-1)(L-x)}{x}, \qquad
    \omega^*_2=-\epsilon_2\epsilon_4\,\omega_4\frac{L(L-1)}{x(x-1)}, \qquad
    \omega^*_3=\epsilon_3\epsilon_4\, \omega_4\frac{L(L-x)}{x-1}.
    \label{eq:omegastar}
\end{equation}
The requirement $\omega_i^*>0$ together with the limit $L\to\infty$, we have
\begin{equation}
    \omega_1^*\simeq\frac{\omega_4 L^2}{|x|}, \qquad \omega_2^*\simeq\frac{\omega_4L^2}{|x(x-1)|}, \qquad \omega_3^*\simeq\frac{\omega_4 L^2}{|x-1|},
\end{equation}
and the Mellin integral becomes
\begin{align}
    \mathcal{A}_4\big|_{\text{chosen frame}}\simeq&\frac{\delta(\im z_2)}{8}\,L^{2(\Delta_1+\Delta_2+\Delta_3)-8}\,|x|^{2-\Delta_1-\Delta_2}\,|1-x|^{2-\Delta_2-\Delta_3}
   \nonumber \\
   &\times \int_0^\infty d\omega_4\, \omega_4^{\sum_i\Delta_i-5}\, A(s,t).
\end{align}
Rescaling $\omega=L^2\omega_4$ turns the power of $L$ into $L^{-2\Delta_4}$, which cancels in~\eqref{eq:Gframe}, while the Mandelstam invariants~\eqref{eq:sij} become
\begin{equation}
    s=\frac{4\omega^2}{x-1}, \qquad t=-\frac{4\omega^2}{x}, \qquad u=-\frac{4\omega^2}{x(x-1)}.
    \label{eq:stu_frame}
\end{equation}
Using~\eqref{eq:PG} and~\eqref{eq:Gframe}, we arrive at
\begin{equation}
    \mathcal{A}_4(\Delta_j,z_i,\bar{z}_i)=\frac{1}{8}\,P(z_i,\bar z_i)\;\delta(\im r)\, F(r),
    \label{eq:A4result}
\end{equation}
with $P$ given in~\eqref{eq:prefactor} and
\begin{equation}
    F(r)=|r|^2\,|1-r|^{2-\Delta_2-\Delta_3} \int_0^\infty d\omega \ \omega^{\sum_i\Delta_i-5}\, A\!\left(\frac{4\omega^2}{r-1},\,-\frac{4\omega^2}{r}\right).
    \label{eq:Fr}
\end{equation}
The factor $\delta(\im r)$ is the familiar statement that four-point celestial amplitudes of massless particles are supported on real cross-ratios~\cite{Pasterski:2017ylz,Lam:2017ofc,Nandan:2019jas,Arkani-Hamed:2020gyp}.

\subsection{Channel decomposition and the energy integrals}
\label{sec:channels}

We introduce
\begin{equation}
    \alpha\equiv\frac{1}{2}\sum_{i=1}^4 \Delta_i-2, \qquad \gamma\equiv\frac{1}{2}(\Delta_1-\Delta_2-\Delta_3+\Delta_4),
    \label{eq:agamma}
\end{equation}
so that the measure in~\eqref{eq:Fr} is $\omega^{2\alpha-1}d\omega$. This frequency integral is naturally written in terms of the squared centre-of-mass energy $E$ of the relevant channel. Changing variables from $\omega$ to $E$. For example, 
$E=s=4\omega^2/(r-1)$ for $r>1$ in the $s$-channel. One finds $\omega^{2\alpha-1}d\omega=2^{-1-2\alpha}\,(r-1)^\alpha\,E^{\alpha-1}dE$. Along each channel the amplitude is evaluated at fixed scattering angle. In the $s$-channel, for instance, $t=-(1-w)E$ with $w=1/r=\cos^2(\vartheta/2)$, where $\vartheta$ is the centre-of-mass scattering angle. The two inequivalent fixed-angle slices of~\eqref{eq:veneziano} are
\begin{equation}
\begin{aligned}
    \ANR(E,w)&\equiv A\bigl(-wE,\,-(1-w)E\bigr)=\frac{\Gamma(wE)\,\Gamma((1-w)E)}{\Gamma(E)}, \\
    \AR(E,w)&\equiv A\bigl(E,\,-(1-w)E\bigr)=\frac{\Gamma(-E)\,\Gamma((1-w)E)}{\Gamma(-wE)},
\end{aligned}
    \label{eq:slices}
\end{equation}
with $0<w<1$. The first is relevant for the $u$-channel, in which $s$ and $t$ are both negative and the amplitude has no poles at physical energies (non-resonant, NR); the second for the $s$- and $t$-channels, in which the energy crosses the resonances at $E=n\in\mathbb{N}$ (resonant, R). The result is summarised in table~\ref{tab:Fr}, in terms of the two energy integrals
\begin{align}
    \JNR(\alpha,w)&=\int_0^\infty dE\, E^{\alpha-1}\, \ANR(E,w), \label{eq:JNR} \\
    \JR(\alpha,w)&=\int_0^\infty dE\, E^{\alpha-1}\, \AR(E+i0,w). \label{eq:JR}
\end{align}

\begin{table}[t]
\centering
\renewcommand{\arraystretch}{1.4}
\begin{tabular}{ccccc}
\toprule
Process & Region & $E$ & $w$ & $2^{1+2\alpha}F(r)$ \\
\midrule
$13\to24$ & $0<r<1$ & $u$ & $r$ & $r^{2+\alpha}(1-r)^{\gamma}\,\JNR(\alpha,r)$ \\
$12\to34$ & $r>1$ & $s$ & $1/r$ & $r^2(r-1)^{\gamma}\,\JR\!\left(\alpha,\tfrac{1}{r}\right)$ \\
$14\to23$ & $r<0$ & $t$ & $1/(1-r)$ & $(-r)^{2+\alpha}(1-r)^{2-\Delta_2-\Delta_3}\,\JR\!\left(\alpha,\tfrac{1}{1-r}\right)$\\
\bottomrule
\end{tabular}
\caption{The function $F(r)$ in~\eqref{eq:A4result} in the three scattering channels. $E$ is the squared centre-of-mass energy of the channel and $w\in(0,1)$ parametrises the scattering angle.}
\label{tab:Fr}
\end{table}

Several features of this result deserve comment. The integrand of $\JR$ has poles at $E=n\in\mathbb{N}$ on the integration path, corresponding to the on-shell production of string resonances. We define the integral with the Feynman prescription, $s\to s+i0$ and $t\to t+i0$ in the $s$- and $t$-channel respectively, which in both cases amounts to $E\to E+i0$. Consequently $\JR$ is complex, whereas $\JNR$ is real for real $\alpha$.

Both integrals converge only for $\re \alpha>1$, because $\ANR\simeq c_0/E$ and $\AR\simeq b_0/E$ as $E\to0$ (see section~\ref{sec:poles}). This infrared behaviour reflects the massless exchange. On the principal series, $\alpha=\frac{i}{2}\sum_j\lambda_j$ is purely imaginary, so the celestial amplitude must be defined by analytic continuation in $\alpha$, as is standard for celestial amplitudes with massless exchanges (see e.g.~\cite{Arkani-Hamed:2020gyp}). No such restriction arises at high energies, owing to the exponential suppression~\eqref{eq:GM}.

Crossing symmetry is manifest in this representation. The relation $\JNR(\alpha,w)=\JNR(\alpha,1-w)$ reflects the symmetry of the $u$-channel under the exchange $1\leftrightarrow3$, which acts as $r\to1-r$, while the same exchange maps the $s$-channel ($r>1$) onto the $t$-channel ($r<0$), consistently with $1/r\to1/(1-r)$. Finally, restoring $\alpha'$ simply rescales both integrals by $(\alpha')^{-\alpha}$, so that the string scale enters the celestial amplitude only through an overall factor. All the dynamical information is therefore contained in the dependence on $\alpha$ and on the scattering angle $w$.

The celestial Veneziano amplitude is thus completely determined by the two functions $\JNR(\alpha,w)$ and $\JR(\alpha,w)$. In the following sections we study their analytic structure in $\alpha$ (section~\ref{sec:poles}), their behaviour for large $\alpha$ (section~\ref{sec:saddle}), and derive exact representations as convergent sums over the poles of the amplitude (section~\ref{sec:residues}).

% ===========================================================================
\section{Analytic structure from the low-energy expansion}
\label{sec:poles}
% ===========================================================================

The singularities of $\JNR$ and $\JR$ as functions of $\alpha$ arise from the endpoints of the energy integration. At high energy, the integrands are exponentially suppressed, eq.~\eqref{eq:GM}; for instance,
\begin{equation}
    \ANR(E,w) \simeq \sqrt{\frac{2\pi}{w(1-w)E}}\;e^{-H(w)E}, \qquad E\to\infty,
    \label{eq:ANRasym}
\end{equation}
where
\begin{equation}
    H(w)=-w\ln w-(1-w)\ln(1-w)>0
    \label{eq:Hw}
\end{equation}
is the Gross--Mende exponent~\eqref{eq:GM} evaluated on either slice, $s\ln|s|+t\ln|t|+u\ln|u|=H(w)E$. The resonant integrand $\AR(E+i0,w)$ is similarly suppressed once the integration contour is rotated slightly into the upper half-plane (appendix~\ref{app:asymptotics}). As a result, the high-energy part of the integrals is an entire function of $\alpha$, and all singularities originate from the low-energy region.

To make this explicit, we use the Taylor series~\cite{NIST:DLMF}
\begin{equation}
    \ln\Gamma(1+z)=-\gamma_{\rm E}\, z +\sum_{k=2}^\infty \frac{\zeta(k)}{k}(-z)^k, \qquad |z|<1,
\end{equation}
where $\gamma_{\rm E}$ is the Euler--Mascheroni constant. Writing $\ANR(E,w)=\frac{1}{w(1-w)E}\,\Gamma(1+wE)\Gamma(1+(1-w)E)/\Gamma(1+E)$, the terms linear in $E$ cancel and
\begin{equation}
\begin{aligned}
    \ANR(E,w)&=\frac{1}{w(1-w)E} \exp\left[\sum_{k=2}^\infty \frac{\zeta(k)}{k}(-E)^k\bigl(w^k+(1-w)^k-1\bigr)\right]\\
    &\equiv\sum_{m=0}^\infty c_m(w)\,E^{m-1}, \qquad |E|<1,
\end{aligned}
    \label{eq:NRtaylor}
\end{equation}
with
\begin{equation}
    c_0=\frac{1}{w(1-w)}, \quad c_1=0, \quad c_2=-\zeta(2), \quad c_3=\zeta(3), \quad c_4=\frac{\zeta(4)}{4}\bigl(7w(1-w)-4\bigr), \ \ldots
    \label{eq:cm}
\end{equation}
Similarly,
\begin{equation}
\begin{aligned}
    \AR(E,w)&=\frac{w}{(1-w)E}\exp \left[\sum_{k=2}^\infty \frac{\zeta(k)}{k}\, E^k \bigl(1+(w-1)^k-w^k\bigr)\right]\\
    &\equiv\sum_{m=0}^\infty b_m(w)\,E^{m-1}, \qquad |E|<1,
\end{aligned}
    \label{eq:Rtaylor}
\end{equation}
with
\begin{equation}
    b_0=\frac{w}{1-w}, \quad b_1=0, \quad b_2=\zeta(2)\,w, \quad b_3=\zeta(3)\,w^2, \quad b_4=\frac{\zeta(4)}{4}\,w\bigl(7-7w+4w^2\bigr), \ \ldots
    \label{eq:bm}
\end{equation}
These coefficients are, of course, nothing but the low-energy expansion~\eqref{eq:lowenergy} evaluated on the slices~\eqref{eq:slices}: for instance, $u/(st)$ gives $c_0$ and $b_0$, and $-\zeta(2)u$ gives $c_2$ and $b_2$.

We now split the integration at some $0<E_0<1$. In the low-energy region the series~\eqref{eq:NRtaylor} converges uniformly and can be integrated term by term:
\begin{equation}
    \JNR(\alpha,w)=\sum_{m=0}^\infty c_m(w)\,\frac{E_0^{\alpha+m-1}}{\alpha+m-1}+\int_{E_0}^{\infty} dE\, E^{\alpha-1}\, \ANR(E,w),
    \label{eq:JNRsplit}
\end{equation}
and analogously for $\JR$ with $c_m\to b_m$ (the $i0$ prescription only affects the second term, since $E_0<1$). The first term provides the meromorphic continuation of $\JNR$ to the whole complex $\alpha$-plane. The second term, by contrast, is an entire function of $\alpha$. We conclude that $\JNR(\alpha,w)$ and $\JR(\alpha,w)$ are meromorphic functions of $\alpha$ with simple poles at
\begin{equation}
    \alpha=1,\,-1,\,-2,\,-3,\,\ldots,
    \label{eq:polelist}
\end{equation}
the residue at $\alpha=1-m$ being $c_m(w)$ and $b_m(w)$, respectively. There is no pole at $\alpha=0$, since $c_1=b_1=0$.

Each of these poles has a direct physical interpretation. The pole at $\alpha=1$ originates from the massless exchange $u/(st)$, that is, from the field-theory limit of the amplitude. The poles at $\alpha=-n$ with $n\geq1$ originate instead from the contact terms of order $\alpha'^{n}$ in~\eqref{eq:lowenergy}, and their residues $c_{n+1}(w)$ and $b_{n+1}(w)$ are the corresponding Wilson coefficients evaluated at fixed angle. This is a concrete realisation of the general relation between the poles of celestial amplitudes in the net conformal dimension and the low-energy expansion of the bulk amplitude~\cite{Arkani-Hamed:2020gyp}.

What is absent from~\eqref{eq:polelist} is equally significant. In a generic theory, the high-energy behaviour of the amplitude leaves its own imprint on the celestial amplitude, in the form of singularities whose location is set by the growth or decay of the amplitude at high energies~\cite{Arkani-Hamed:2020gyp}. For the Veneziano amplitude, the exponential softness~\eqref{eq:GM} ensures that the high-energy part of the integral is entire, so that the only singularities are those dictated by the low-energy expansion. In particular, none of the poles lies on the principal series $\re \alpha=0$, and the celestial Veneziano amplitude is finite there.

% ===========================================================================
\section{Large-\texorpdfstring{$\alpha$}{alpha} behaviour and the Gross--Mende saddle}
\label{sec:saddle}
% ===========================================================================

While the poles of $\JNR$ and $\JR$ are dictated by the low-energy expansion, their behaviour for large $\alpha$ probes the high-energy regime of the amplitude. In this section we derive the leading asymptotics using Laplace's method~\cite{Bender:1999box,Wong:2001}. Throughout, ``large $\alpha$'' refers to $\alpha\to+\infty$; the results extend to $|\alpha|\to\infty$ in a sector around the positive real axis.

\subsection{Non-resonant integral}

Using the Euler integral for the beta function, which converges since $wE>0$ and $(1-w)E>0$, we write
\begin{align}
    \JNR(\alpha,w)&=\int_0^\infty dE\, E^{\alpha-1} \int_0^1 dy \ y^{wE-1}(1-y)^{(1-w)E-1} \nonumber \\
    &= \int_0^\infty dE\, E^{\alpha-1} \int_0^1 \frac{dy}{y(1-y)}\, e^{-E\Lambda_w(y)} \nonumber \\
    &= \Gamma(\alpha) \int_0^1 \frac{dy}{y(1-y)}\, \Lambda_w(y)^{-\alpha},
    \label{eq:JNRy}
\end{align}
where
\begin{equation}
    \Lambda_w(y)=-w\ln y-(1-w)\ln(1-y).
    \label{eq:Lambda}
\end{equation}
On $0<y<1$, $\Lambda_w(y)$ has a unique minimum at $y=w$, with $\Lambda_w(w)=H(w)$ and $\Lambda''_w(w)=1/[w(1-w)]$. This is precisely the saddle point of the Koba--Nielsen factor $y^{-s}(1-y)^{-t}$ found by Gross and Mende~\cite{Gross:1987kza,Gross:1987ar}. For large $\alpha$ the integral is dominated by its neighbourhood, where
\begin{equation}
    \ln\Lambda_w(y)= \ln H(w)+\frac{1}{2}\frac{\Lambda''_w(w)}{H(w)}(y-w)^2 +\ldots
    =\ln H(w)+\frac{(y-w)^2}{2w(1-w)H(w)} +\ldots
\end{equation}
Performing the Gaussian integral gives
\begin{equation}
\begin{aligned}
    \JNR(\alpha,w)&= \frac{\Gamma(\alpha)\,H(w)^{-\alpha}}{w(1-w)}\int_{-\infty}^{\infty} dy\; e^{-\frac{\alpha}{2}\frac{(y-w)^2}{w(1-w)H(w)}}\bigl[1+\mathcal{O}(\alpha^{-1})\bigr]\\
    &=\sqrt{\frac{2\pi}{\alpha\,w(1-w)}}\;\Gamma(\alpha)\,H(w)^{\frac{1}{2}-\alpha}\bigl[1+\mathcal{O}(\alpha^{-1})\bigr].
\end{aligned}
    \label{eq:JNRsaddle}
\end{equation}
The same result follows from inserting the fixed-angle asymptotics~\eqref{eq:ANRasym} into~\eqref{eq:JNR}: the integral is then dominated by $E\sim \alpha/H(w)$, and $\int dE\,E^{\alpha-3/2}e^{-HE}=\Gamma(\alpha-\frac12)H^{\frac12-\alpha}\simeq\Gamma(\alpha)\alpha^{-1/2}H^{\frac12-\alpha}$. Large conformal weights therefore probe the fixed-angle, high-energy regime of the amplitude, and the growth $\Gamma(\alpha)H(w)^{-\alpha}$ is controlled by the Gross--Mende exponent.

\subsection{Resonant integral}

A naive application of the same strategy to $\JR$ fails: the Euler integral for $\Gamma(-E)\Gamma((1-w)E)/\Gamma(-wE)$ requires $\re(-E)>0$, and formally it would produce the exponent $\ln y-(1-w)\ln(1-y)$, which is not positive on $(0,1)$. Instead, we use the reflection formula to write
\begin{equation}
    \AR(E,w)=\frac{\sin(\pi w E)}{\sin(\pi E)}\;\frac{\Gamma(1+wE)\,\Gamma((1-w)E)}{\Gamma(1+E)},
    \label{eq:ARreflection}
\end{equation}
which isolates the resonance poles in the trigonometric factor. The remaining ratio admits an Euler representation, 
\begin{equation}
    \int_0^1 \frac{dy}{1-y}\, y^{wE} (1-y)^{(1-w)E}=\int_0^1 \frac{dy}{1-y}\,e^{-E\Lambda_w(y)}. 
\end{equation}
The trigonometric factor can be expanded as
\begin{equation}
    \frac{\sin(\pi w E)}{\sin(\pi E)}=\sum_{k=0}^\infty \left(e^{i\pi(2k+1-w)E}-e^{i\pi(2k+1+w)E} \right).
\end{equation}
Since $\Lambda_w(y)\geq H(w)>0$, the integral over $E$ can now be performed term by term, giving
\begin{equation}
    \JR(\alpha,w)=\Gamma(\alpha) \int_0^1 \frac{dy}{1-y} \sum_{k=0}^\infty \Bigl[\bigl(\Lambda_w(y)-i\pi(2k+1-w)\bigr)^{-\alpha}-\bigl(\Lambda_w(y)-i\pi(2k+1+w)\bigr)^{-\alpha}\Bigr].
    \label{eq:JRsum}
\end{equation}
In terms of the Hurwitz zeta function $\zeta(\alpha,q)=\sum_{k=0}^\infty (k+q)^{-\alpha}$~\cite{NIST:DLMF}, this reads
\begin{equation}
    \JR(\alpha,w)=\frac{\Gamma(\alpha)\,e^{i\frac{\pi}{2}\alpha}}{(2\pi)^\alpha}\int_0^1 \frac{dy}{1-y} \Bigl[ \zeta\bigl(\alpha,q_-(y)\bigr)-\zeta\bigl(\alpha,q_+(y)\bigr)\Bigr],
    \label{eq:JRhurwitz}
\end{equation}
where
\begin{equation}
        q_\pm(y)=\frac{1\pm w}{2}+\frac{i\Lambda_w(y)}{2\pi}.
\end{equation}

For large $\alpha$ and $\re q>-\frac12$, the Hurwitz zeta function is dominated by its first term, $\zeta(\alpha,q)\simeq q^{-\alpha}$. Keeping the leading term of each zeta function,\footnote{For real $\alpha$, the $q_+$ term is exponentially suppressed relative to the $q_-$ term since $|q_+|>|q_-|$, and the terms with $k\geq1$ in~\eqref{eq:JRsum} are suppressed even further.}
\begin{align}
    \JR(\alpha,w)\simeq \frac{\Gamma(\alpha)\,e^{i\frac{\pi}{2}\alpha}}{(2\pi)^\alpha} \int_0^1 \frac{dy}{1-y} \Bigl[ q_-(y)^{-\alpha}-q_+(y)^{-\alpha} \Bigr].
\end{align}
Both terms have a saddle point at $y=w$, where
\begin{equation}
    \ln q_\pm(y)= \ln q_\pm(w)+\frac{i}{4\pi\, w(1-w)\, q_\pm(w)}\,(y-w)^2+\ldots
\end{equation}
Since $\re[i/q_\pm(w)]>0$, the Gaussian integrals converge along the real $y$-axis, and we obtain
\begin{equation}
\begin{aligned}
    \JR(\alpha,w)\simeq{}& \frac{\Gamma(\alpha)\,e^{i\frac{\pi}{4}(2\alpha-1)}}{(2\pi)^{\alpha-1}}\sqrt{\frac{w}{\alpha(1-w)}}\\
    &\times\left[ \left(\frac{1-w}{2}+i\frac{H(w)}{2\pi} \right)^{\frac{1}{2}-\alpha}-\left(\frac{1+w}{2}+i\frac{H(w)}{2\pi} \right)^{\frac{1}{2}-\alpha} \right].
\end{aligned}
    \label{eq:JRsaddle_q}
\end{equation}
Noting that $q_\pm(w)=\frac{i}{2\pi}\Ht_\pm(w)$ with
\begin{equation}
    \Ht_\pm(w)\equiv H(w)-i\pi(1\pm w),
    \label{eq:Htilde}
\end{equation}
this can be written more compactly as
\begin{equation}
    \JR(\alpha,w)\simeq\sqrt{\frac{2\pi w}{\alpha(1-w)}}\;\Gamma(\alpha)\Bigl[\Ht_-(w)^{\frac12-\alpha}-\Ht_+(w)^{\frac12-\alpha}\Bigr],
    \label{eq:JRsaddle}
\end{equation}
which makes the parallel with~\eqref{eq:JNRsaddle} manifest. The resonances complexify the Gross--Mende exponent, $H\to\Ht_\pm$; in particular, the dominant term reflects the behaviour $\AR(E+i0,w)\sim e^{-\Ht_-(w)E}$ of the integrand at high energies (appendix~\ref{app:asymptotics}).

% ===========================================================================
\section{Exact representation as a sum over residues}
\label{sec:residues}
% ===========================================================================

We now derive exact representations of $\JNR$ and $\JR$, valid for all values of $\alpha$. Given the Mellin-type form of~\eqref{eq:JNR} and~\eqref{eq:JR}, it is tempting to rewrite them as integrals over a Hankel contour, as suggested in ref.~\cite{Stieberger:2018edy}, close the contour at infinity and evaluate the integrals as sums over residues. This requires, however, that the integrand falls off suitably in all directions of the complex $E$-plane, which is not the case here. As shown in appendix~\ref{app:asymptotics},
\begin{equation}
    \ANR(E,w)\simeq \sqrt{\frac{2\pi}{w(1-w)E}}\;e^{-H(w)E}, \qquad |\arg E|<\pi,
    \label{eq:ANRall}
\end{equation}
away from the poles on the negative real axis. Since $H(w)>0$ for $0<w<1$, the integrand is exponentially suppressed for $|\arg E|<\frac{\pi}{2}$ but grows exponentially for $\frac{\pi}{2}<|\arg E|<\pi$. Similarly, in the upper half-plane,
\begin{equation}
    \AR(E,w)\simeq \sqrt{\frac{2\pi w}{(1-w)E}}\;e^{-\Ht_-(w)E}, \qquad 0<\arg E<\pi,
    \label{eq:ARupper}
\end{equation}
with $\Ht_-$ defined in~\eqref{eq:Htilde}. Writing $E=Re^{i\phi}$, $\AR$ is exponentially suppressed for $0\leq\phi<\pi-\chi_w$ and grows for $\pi-\chi_w<\phi<\pi$, where
\begin{equation}
    \chi_w =\arctan\left(\frac{H(w)}{\pi(1-w)} \right)\in\left(0,\tfrac{\pi}{2}\right).
    \label{eq:critical_angle}
\end{equation}
Our strategy is to strip off the exponential factor responsible for the growth and to absorb it into the weight of a Stieltjes transform~\cite{Widder:1941}, which decays as $1/E$ in all directions. The remaining part of the integrand is bounded at infinity, so that the contour can then be closed.

\begin{figure}[t]
\centering
\begin{tikzpicture}[>=Stealth, scale=0.92,
    mid arrow/.style={postaction={decorate},decoration={markings,mark=at position #1 with {\arrow{Stealth[length=2.2mm]}}}},
    cut/.style={decorate,decoration={zigzag,amplitude=0.6pt,segment length=2.5pt},gray!80!black},
    contour/.style={very thick,blue!65!black},
    lab/.style={blue!65!black,font=\small},
    pole/.style={red!75!black,font=\small}]
% ----------------------------- panel (a)
\begin{scope}
  \def\R{2.4}\def\r{0.3}\def\d{0.13}
  \pgfmathsetmacro{\aR}{asin(\d/\R)}
  \pgfmathsetmacro{\ar}{asin(\d/\r)}
  \draw[->,gray!70] (-3.0,0) -- (3.0,0) node[right,black] {\small $\re E$};
  \draw[->,gray!70] (0,-2.7) -- (0,2.8) node[above,black] {\small $\im E$};
  \draw[cut] (0,0) -- (2.8,0);
  \foreach \x in {-0.6,-1.2,-1.8,-2.4} \node[pole] at (\x,0) {$\times$};
  \foreach \x in {-1.45,-2.9} \node[pole] at (\x,0) {$\times$};
  \draw[contour,mid arrow=0.6] ({\r*cos(\ar)},\d) -- ({\R*cos(\aR)},\d);
  \draw[contour,mid arrow=0.25] ({\R*cos(\aR)},\d) arc[start angle=\aR,end angle=360-\aR,radius=\R];
  \draw[contour,mid arrow=0.6] ({\R*cos(\aR)},-\d) -- ({\r*cos(\ar)},-\d);
  \draw[contour] ({\r*cos(\ar)},-\d) arc[start angle=360-\ar,end angle=\ar,radius=\r];
  \node[lab] at (1.3,0.42) {$\psi^+$};
  \node[lab] at (1.3,-0.44) {$\psi^-$};
  \node[lab] at (-0.2,0.52) {$C_0$};
  \node[lab] at (52:2.8) {$C_\infty$};
  \node at (-2.2,2.4) {(a)};
\end{scope}
% ----------------------------- panel (b)
\begin{scope}[xshift=7.2cm]
  \def\R{2.4}\def\r{0.3}\def\d{0.13}\def\th{40}
  \pgfmathsetmacro{\aR}{asin(\d/\R)}
  \pgfmathsetmacro{\ar}{asin(\d/\r)}
  \fill[orange!18] (0,0) -- (1.95,0) arc[start angle=0,end angle=\th,radius=1.95] -- cycle;
  \draw[->,gray!70] (-3.0,0) -- (3.0,0) node[right,black] {\small $\re E$};
  \draw[->,gray!70] (0,-2.7) -- (0,2.8) node[above,black] {\small $\im E$};
  \draw[dashed,gray] (0,0) -- (162:2.9) node[above left,black] {\small $\theta_c$};
  \draw[gray] (0.55,0) arc[start angle=0,end angle=\th,radius=0.55];
  \node at ({\th/2}:0.78) {\small $\theta$};
  \foreach \x in {0.75,1.5,2.25} \node[pole] at (\x,0) {$\times$};
  \foreach \x in {-0.85,-1.7,-2.55} \node[pole] at (\x,0) {$\times$};
  \begin{scope}[rotate=\th]
    \draw[cut] (0,0) -- (2.8,0);
    \draw[contour,mid arrow=0.6] ({\r*cos(\ar)},\d) -- ({\R*cos(\aR)},\d);
    \draw[contour,mid arrow=0.25] ({\R*cos(\aR)},\d) arc[start angle=\aR,end angle=360-\aR,radius=\R];
    \draw[contour,mid arrow=0.6] ({\R*cos(\aR)},-\d) -- ({\r*cos(\ar)},-\d);
    \draw[contour] ({\r*cos(\ar)},-\d) arc[start angle=360-\ar,end angle=\ar,radius=\r];
    \node[lab] at (1.55,0.48) {$\psi_\theta^+$};
    \node[lab] at (1.55,-0.48) {$\psi_\theta^-$};
  \end{scope}
  \node[lab] at (-60:2.75) {$C_\infty$};
  \node at (-2.2,2.4) {(b)};
\end{scope}
\end{tikzpicture}
\caption{Integration contours in the complex $E$-plane. (a) Contour $\mathcal{C}$ for $\JNR$: a keyhole around the positive real axis, across which the Stieltjes transform $K_\alpha$ is discontinuous (zigzag line). The crosses denote the poles of $\ANR$ at $E=-m/w$ and $E=-n/(1-w)$. (b) Contour $\mathcal{C}_\theta$ for $\JR$: a keyhole around the ray $\psi_\theta$, across which $\Kt_\alpha$ is discontinuous. The crosses denote the poles of $\AR$ at $E=n$ ($s$-channel resonances) and $E=-m/(1-w)$. The shaded wedge contains no singularities and relates the integral along $\psi_\theta$ to $\JR$, provided $\theta<\theta_c=\pi-\chi_w$.}
\label{fig:contours}
\end{figure}

\subsection{Non-resonant integral}
\label{sec:residuesNR}

Stripping off the exponential part~\eqref{eq:ANRall}, we define
\begin{equation}
    G_w(E)=e^{H(w)E}\,\ANR(E,w), \qquad \xi_\alpha(E)=E^{\alpha-1}e^{-H(w)E},
\end{equation}
so that $G_w(E)=\mathcal{O}(E^{-1/2})$ as $|E|\to\infty$ in all directions (along arcs avoiding the poles on the negative real axis) and
\begin{equation}
    \JNR(\alpha,w)=\int_0^\infty dE \ \xi_\alpha(E)\,G_w(E).
    \label{eq:JNRxiG}
\end{equation}
We introduce the Stieltjes transform of the weight $\xi_\alpha$,
\begin{equation}
    K_\alpha(\eta)=\int_0^\infty dE' \,\frac{\xi_\alpha(E')}{E'-\eta}, \qquad \eta \notin [0,\infty).
    \label{eq:Stieltjes}
\end{equation}
As shown in appendix~\ref{app:stieltjes}, $K_\alpha$ is given in closed form by
\begin{equation}
    K_\alpha(\eta)=\Gamma(\alpha)\,e^{-H(w)\eta}\,(-\eta)^{\alpha-1}\,\Gamma\bigl(1-\alpha,-H(w)\eta\bigr),
    \label{eq:Kclosed}
\end{equation}
where $\Gamma(s,x)=\int_x^\infty d\tau\,\tau^{s-1}e^{-\tau}$ is the upper incomplete gamma function. Three properties make $K_\alpha$ suited to our purpose. First, it decays at infinity in all directions,
\begin{equation}
    K_\alpha(\eta)= -\frac{\Gamma(\alpha)}{H(w)^{\alpha}\,\eta}+\mathcal{O}(\eta^{-2}).
    \label{eq:Kasym}
\end{equation}
Second, it is discontinuous across the positive real axis, where its weight is supported,
\begin{equation}
    K_\alpha(E+i0)-K_\alpha(E-i0)=2\pi i\,\xi_\alpha(E), \qquad E>0.
    \label{eq:Kdisc}
\end{equation}
Third, for $\re \alpha>1$ it is finite at the origin,
\begin{equation}
    K_\alpha(0)=\Gamma(\alpha-1)\,H(w)^{1-\alpha}.
    \label{eq:K0}
\end{equation}

Consider now the contour integral of $K_\alpha(E)\,G_w(E)$ along the keyhole contour $\mathcal{C}=\psi^++C_\infty-\psi^-+C_0$ shown in figure~\ref{fig:contours}(a). Here $\psi^\pm$ run along the upper and lower edges of the positive real axis, $C_\infty$ is a large circle traversed counter-clockwise and $C_0$ a small circle around the origin traversed clockwise. By the residue theorem,
\begin{equation}
    \oint_\mathcal{C} dE \ K_\alpha(E)\,G_w(E)=2\pi i \sum_{E^*\neq0} \Res_{E=E^*}\bigl[K_\alpha(E)\,G_w(E)\bigr],
    \label{eq:resNR}
\end{equation}
where the sum runs over all poles of $G_w$ except the one at the origin, which is excluded by $C_0$.

We now evaluate the contributions to the left-hand side of~\eqref{eq:resNR}. By~\eqref{eq:Kdisc}, the two edges of the cut reproduce the integral of interest,
\begin{equation}
    \int_{\psi^+-\psi^-} \!dE \ K_\alpha(E)\,G_w(E) = \int_0^\infty \!dE\, \bigl[K_\alpha(E+i0)-K_\alpha(E-i0) \bigr]G_w(E)=2\pi i\, \JNR(\alpha,w).
\end{equation}
Since $K_\alpha(E)\,G_w(E)=\mathcal{O}(E^{-3/2})$ at infinity by~\eqref{eq:Kasym}, the contribution of $C_\infty$ vanishes as its radius goes to infinity. Finally, near the origin $G_w(E)\simeq c_0/E$, and by~\eqref{eq:K0} the clockwise integral around the origin gives
\begin{equation}
    \oint_{C_0} dE \ K_\alpha(E)\,G_w(E) = -2\pi i \,\frac{\Gamma(\alpha-1)\,H(w)^{1-\alpha}}{w(1-w)}.
\end{equation}
Eq.~\eqref{eq:resNR} thus becomes
\begin{equation}
    \JNR(\alpha,w)= \frac{\Gamma(\alpha-1)\,H(w)^{1-\alpha}}{w(1-w)}+\sum_{E^*\neq0} \Res_{E=E^*}\bigl[K_\alpha(E)\,G_w(E)\bigr].
    \label{eq:JNRres1}
\end{equation}

For generic $w$, the poles of $G_w$ away from the origin are the simple poles of $\Gamma(wE)$ at $E=-m/w$ and of $\Gamma((1-w)E)$ at $E=-n/(1-w)$, with $m,n=1,2,3,\ldots$ (for rational $w$ two such poles may coincide at a negative integer, where the zero of $1/\Gamma(E)$ reduces the double pole to a simple one; the result below then holds by continuity in $w$). Using the reflection formula, the residues of $\ANR$ at $E=-m/w$ are
\begin{equation}
    \Res_{E=-\frac{m}{w}}\ANR(E,w)=\frac{\Gamma\bigl(1+\frac{m}{w}\bigr)}{w\, m!\;\Gamma\bigl(1+\frac{m}{w}-m\bigr)}\equiv R_m(w),
    \label{eq:Rm}
\end{equation}
and, by the symmetry $w\leftrightarrow1-w$ of $\ANR$, those at $E=-n/(1-w)$ are $R_n(1-w)$. Since
\begin{equation}
    \Res_{E=-c}\bigl[K_\alpha(E)\,G_w(E)\bigr]=e^{-H(w)c}\,K_\alpha(-c)\Res_{E=-c}\ANR(E,w),
\end{equation}
the exponential factors cancel against those in~\eqref{eq:Kclosed}, and we obtain
\begin{align}
    \JNR(\alpha,w)=\ & \frac{\Gamma(\alpha-1)\,H(w)^{1-\alpha}}{w(1-w)}+\Gamma(\alpha)\sum_{m=1}^\infty R_m(w) \left( \frac{m}{w}\right)^{\alpha-1} \Gamma\left(1-\alpha,\frac{m}{w}H(w)\right)\nonumber \\
    &+\Gamma(\alpha)\sum_{n=1}^\infty R_n(1-w) \left( \frac{n}{1-w}\right)^{\alpha-1} \Gamma\left(1-\alpha,\frac{n}{1-w}H(w)\right).
    \label{eq:JNRres}
\end{align}

The convergence of~\eqref{eq:JNRres} relies on a precise cancellation. By Stirling's formula, $R_m(w)\sim e^{mH(w)/w}\,m^{-1/2}$, while $\Gamma(1-\alpha,x)\sim x^{-\alpha}e^{-x}$ for large $x$. The exponential growth of the residues is therefore exactly compensated by the incomplete gamma functions, and the terms of the series decay as $m^{-3/2}$, uniformly in $\alpha$ on compact sets. As a consequence, although~\eqref{eq:JNRres} was derived for $\re \alpha>1$, its right-hand side is meromorphic in the whole complex $\alpha$-plane, since $\Gamma(1-\alpha,x)$ is entire in $\alpha$ for $x>0$. It therefore provides the analytic continuation of $\JNR$, in particular to the principal series $\re \alpha=0$.

The pole structure found in section~\ref{sec:poles} is also manifest in~\eqref{eq:JNRres}. The pole at $\alpha=1$ comes entirely from the first term and has residue $c_0=1/[w(1-w)]$. At $\alpha=0$, both $\Gamma(\alpha-1)\simeq-1/\alpha$ and $\Gamma(\alpha)\simeq1/\alpha$ are singular, and, using $\Gamma(1,x)=e^{-x}$, the residue of~\eqref{eq:JNRres} reads
\begin{equation}
    \Res_{\alpha=0}\JNR(\alpha,w)=-\frac{H(w)}{w(1-w)}+\sum_{m=1}^\infty R_m(w)\,\frac{w}{m}\,e^{-\frac{m}{w}H(w)}+\sum_{n=1}^\infty R_n(1-w)\,\frac{1-w}{n}\,e^{-\frac{n}{1-w}H(w)}.
    \label{eq:resa0}
\end{equation}
However, from the low-energy $E$ expansion (\ref{eq:JNRsplit}), we expect that the residue at $\alpha=0$ equals $c_1$. To obtain this result, the two infinite sums must cancel each other precisely. Let consider the integration over a large circle $C_\infty$, i.e.
\begin{equation}
   - \oint_{C_\infty} dE \ \frac{G_w(E)}{E}=0.
\end{equation}
This integral clearly vanishes as the integrand decays as $E^{-3/2}$ at infinity. Accordingly the sum of all its residues vanishes. At $E=-m/w$ and $E=-n/(1-w)$, its residues are precisely the terms of the two series in~\eqref{eq:resa0}, since $\Res_{E=-m/w}G_w=e^{-\frac{m}{w}H}R_m(w)$ and $-1/E=w/m$ there, and similarly for the second family. At the origin, the expansion $G_w(E)=e^{H(w)E}\ANR(E,w)=c_0/E+\bigl(c_0H(w)+c_1\bigr)+\mathcal{O}(E)$ implies that its residue at $E=0$ is $-\bigl(c_0H(w)+c_1\bigr)$. Hence,
\begin{equation}
    \sum_{m=1}^\infty R_m(w)\,\frac{w}{m}\,e^{-\frac{m}{w}H(w)}+\sum_{n=1}^\infty R_n(1-w)\,\frac{1-w}{n}\,e^{-\frac{n}{1-w}H(w)}=c_0H(w)+c_1.
\end{equation}
Substituting back to (\ref{eq:resa0}) yields
\begin{equation}
    \Res_{\alpha=0}\JNR(\alpha,w)=-\frac{H(w)}{w(1-w)}+\frac{H(w)}{w(1-w)}+c_1=c_1=0 .
\end{equation}
The same argument applied to $-G_w(E)/E^{k+1}$ shows that the combined residues at $\alpha=-k$, $k=1,2,\ldots$, reproduce the coefficients $c_{k+1}$ obtained in section~\ref{sec:poles}. Physically, eq.~\eqref{eq:JNRres} expresses the celestial amplitude as a massless-exchange term plus a sum over the string resonances in the crossed channels, $s=m$ and $t=n$, each weighted by an incomplete gamma function.

\subsection{Resonant integral}
\label{sec:residuesR}

The same strategy applies to $\JR$, with two modifications: the exponential factor to be stripped off is now complex, and the poles at $E=n$ now lie on the positive real axis. Guided by~\eqref{eq:ARupper}, we define
\begin{equation}
    \Gt_w(E)=e^{\Ht_-(w)E}\,\AR(E,w), \qquad \xit_\alpha(E)=E^{\alpha-1}e^{-\Ht_-(w)E},
\end{equation}
with $\Ht_-(w)=H(w)-i\pi(1-w)$. In the upper half-plane $\Gt_w(E)=\mathcal{O}(E^{-1/2})$ by construction, while in the lower half-plane $\AR\sim e^{-\Ht_-(w)^*E}$ and hence $\Gt_w(E)\sim E^{-1/2}e^{-2\pi i(1-w)E}$, which is bounded as well (appendix~\ref{app:asymptotics}).

To keep the discontinuity of the Stieltjes transform away from the poles at $E=n$, we take the integration path of the transform to be a ray $\psi_\theta=\{E=\rho\, e^{i\theta},\ \rho>0\}$ in the upper half-plane,
\begin{equation}
    \Kt_\alpha(\eta)= \int_{\psi_\theta} dE' \,\frac{\xit_\alpha(E')}{E'-\eta}, \qquad \eta \notin \psi_\theta,
    \label{eq:StieltjesRay}
\end{equation}
where the angle $\theta$ is restricted by $0<\theta<\pi-\chi_w$ so that $\xit_\alpha$ decays along $\psi_\theta$. Using $\frac{1}{x-(x_0\pm i0)}=\text{PV}\frac{1}{x-x_0}\pm i\pi\,\delta(x-x_0)$, one finds
\begin{equation}
    \Kt_\alpha(\eta e^{i0})-\Kt_\alpha(\eta e^{-i0})=2\pi i\, \xit_\alpha(\eta), \qquad \eta\in \psi_\theta.
\end{equation}
The closed form~\eqref{eq:Kclosed} continues to hold with $H$ replaced by $\Ht_-$, provided that the branches are chosen appropriately (appendix~\ref{app:stieltjes}), and $\Kt_\alpha(0)=\Gamma(\alpha-1)\Ht_-^{1-\alpha}$.

We now integrate $\Kt_\alpha(E)\,\Gt_w(E)$ along the keyhole contour $\mathcal{C}_\theta=\psi_\theta^+ + C_\infty -\psi^-_\theta +C_0$ around the ray $\psi_\theta$, shown in figure~\ref{fig:contours}(b). As before, the large circle does not contribute, and the small circle gives $-2\pi i\, b_0\,\Gamma(\alpha-1)\Ht_-^{1-\alpha}$ with $b_0=w/(1-w)$. The two edges of the cut give
\begin{equation}
    \int_{\psi_\theta^+-\psi^-_\theta} dE\, \Kt_\alpha(E)\,\Gt_w(E)=\int_{\psi_\theta} dE\, \bigl[\Kt_\alpha(Ee^{i0})-\Kt_\alpha(Ee^{-i0})\bigr]\Gt_w(E)=2\pi i\, \JR^{\theta}(\alpha,w),
\end{equation}
where
\begin{equation}
    \JR^{\theta}(\alpha,w)= \int_{\psi_\theta} dE \ E^{\alpha-1}\AR(E,w).
\end{equation}
The integral $\JR^\theta$ is related to $\JR$ by Cauchy's theorem applied to the wedge $0^+\leq\arg E\leq\theta$ (shaded in figure~\ref{fig:contours}(b)), which contains no singularities: the poles at $E=n$ lie below its lower edge by virtue of the $i0$ prescription. Thus
\begin{equation}
    \JR(\alpha,w)-\JR^\theta(\alpha,w)+\int_{\mathcal{C}_{\rm arc}} dE \ E^{\alpha-1}\AR(E,w) =0,
\end{equation}
where $\mathcal{C}_{\rm arc}$ is the arc at infinity, $0<\arg E<\theta$. By~\eqref{eq:ARupper}, its contribution vanishes if and only if
\begin{equation}
    0<\theta<\theta_c\equiv\pi-\chi_w,
\end{equation}
with $\chi_w$ given in~\eqref{eq:critical_angle}. For such $\theta$, $\JR=\JR^\theta$, and the residue theorem yields
\begin{equation}
    \JR(\alpha,w)= \frac{w}{1-w}\,\Gamma(\alpha-1)\,\Ht_-(w)^{1-\alpha}+\sum_{E^*\neq0} \Res_{E=E^*}\bigl[\Kt_\alpha(E)\,\Gt_w(E)\bigr],
\end{equation}
independently of $\theta$.

The poles of $\Gt_w$ are located at $E=n$ and $E=-m/(1-w)$, with $n,m=1,2,3,\ldots$. The residues of $\AR$ at the former are the residues of the Veneziano amplitude at the $s$-channel resonances, evaluated at fixed angle,
\begin{equation}
    \Res_{E=n}\AR(E,w)=\Res_{s=n}A(s,t)\Big|_{t=-(1-w)n}=\frac{(-1)^{n+1}}{n!}\,\frac{\Gamma((1-w)n)}{\Gamma(-wn)}\equiv S_n(w),
    \label{eq:Sn}
\end{equation}
which vanish whenever $wn\in\mathbb{Z}$. The residues at $E=-m/(1-w)$, which correspond to the $t$-channel poles $t=m$, are related to those of $\ANR$ by $\AR(E,w)/\ANR(E,w)=w\sin(\pi wE)/\sin(\pi E)$, which gives $(-1)^m\,w\,R_m(1-w)$. Evaluating $\Kt_\alpha$ at the poles (appendix~\ref{app:stieltjes}), we finally obtain
\begin{align}
    \JR(\alpha,w)=\ & \frac{w}{1-w}\,\Gamma(\alpha-1)\,\Ht_-(w)^{1-\alpha}+\Gamma(\alpha)\sum_{n=1}^\infty S_n(w)\, e^{i\pi(\alpha-1)}\, n^{\alpha-1}\,\Gamma\bigl(1-\alpha,-n\Ht_-(w) \bigr) \nonumber \\
    &+w\,\Gamma(\alpha)\sum_{m=1}^\infty (-1)^m R_m(1-w)\left(\frac{m}{1-w}\right)^{\alpha-1}\Gamma\left(1-\alpha,\frac{m}{1-w}\Ht_-(w)  \right),
    \label{eq:JRres}
\end{align}
where $\Gamma(1-\alpha,\cdot)$ denotes the principal branch. As in the non-resonant case, the terms of both series decay as $n^{-3/2}$, the right-hand side is meromorphic in $\alpha$ and provides the analytic continuation of $\JR$, and the poles at $\alpha=1,-1,-2,\ldots$ have residues $b_0,b_2,b_3,\ldots$. The first series is a sum over the $s$-channel resonances that are produced on shell, while the second runs over the $t$-channel poles. Choosing instead the prescription $E\to E-i0$ would amount to taking the complex conjugate of~\eqref{eq:JRres} for real $\alpha$. 

% ===========================================================================
\section{Conclusions}
\label{sec:conclusions}
% ===========================================================================

In this paper we have studied the celestial counterpart of the four-point Veneziano amplitude. Using conformal covariance and momentum conservation, we reduced the celestial amplitude to a single function of the real cross-ratio. In each scattering channel, this function is the Mellin transform of the amplitude at fixed scattering angle with respect to the squared centre-of-mass energy. The whole celestial amplitude is then controlled by two functions of the net conformal weight $\alpha$ and of the scattering angle $w$. The first is the non-resonant integral $\JNR$, which describes the $u$-channel. The second is the resonant integral $\JR$, which describes the $s$- and $t$-channels and requires the Feynman prescription because of the on-shell resonances.

The celestial Veneziano amplitude provides a transparent illustration of how ultraviolet and infrared physics are encoded in the celestial basis. The low-energy expansion of the amplitude determines all of its singularities in $\alpha$. The massless exchange gives a pole at $\alpha=1$, and the contact terms of order $\alpha'^n$ give poles at $\alpha=-n$, with residues equal to the corresponding Wilson coefficients at fixed angle. The high-energy behaviour, on the other hand, manifests itself in two ways. The exponential softness of the amplitude ensures that no further singularities arise, so that the celestial amplitude is finite on the principal series. It also controls the asymptotic growth of the celestial amplitude for large positive \(\alpha\), which is governed by the Gross–Mende saddle point. In this regime, large \(\alpha\) probes the fixed-angle, high-energy behaviour of string scattering. In the resonant channels, the on-shell resonances complexify the Gross--Mende exponent, $H(w)\to H(w)-i\pi(1\mp w)$, a feature which is closely tied to the Stokes phenomenon exhibited by the fixed-angle amplitude across the real energy axis.

The exact residue representations derived in section~\ref{sec:residues} interpolate between these two regimes. They express $\JNR$ and $\JR$ as a massless-exchange term plus convergent sums over the string resonances, in which the exponential growth of the residues of the amplitude is precisely compensated by incomplete gamma functions. These representations are valid for arbitrary complex conformal dimensions, including the principal series, and they make explicit how the infinite tower of string states contributes to the celestial amplitude.  The poles of the gamma-function prefactors reproduce the pole locations dictated by the low-energy expansion, while the corresponding residues, after combining the infinite sums, recover the low-energy coefficients. In particular, the cancellation of the apparent pole at \(\alpha=0\) reflecting the absence of an \(\mathcal O(\alpha'^0)\) contact term was demonstrated. 

To construct an exact summation representation, the method used is based on a Stieltjes transform whose weight absorbs the exponential high-energy behaviour of the integrand, possibly along a rotated ray and relies on the meromorphic pole structure and suitable fixed-angle asymptotic bounds of the amplitude. It may therefore provide a useful approach to celestial amplitudes of ultraviolet-soft theories with analogous analytic properties.

% ===========================================================================
\appendix
\section{Asymptotics of the integrands}
\label{app:asymptotics}
% ===========================================================================

In this appendix we derive the large-$|E|$ behaviour of the fixed-angle amplitudes~\eqref{eq:slices}, which is used in sections~\ref{sec:poles}--\ref{sec:residues}. The basic ingredient is Stirling's formula~\cite{NIST:DLMF},
\begin{equation}
    \ln\Gamma(z)
    =
    \left(z-\frac12\right)\ln z-z
    +\frac12\ln(2\pi)+\mathcal{O}(z^{-1}),
\end{equation}
which is valid uniformly in $|\arg z|\leq\pi-\delta$ for any $\delta>0$.

\paragraph{Non-resonant integrand.}
Applying Stirling's formula to the three gamma functions in $\ANR$ gives
\begin{equation}
    \ANR(E,w)
    =
    \frac{\Gamma(wE)\Gamma((1-w)E)}{\Gamma(E)}
    \simeq
    \sqrt{\frac{2\pi}{w(1-w)E}}\,
    e^{-H(w)E},
    \qquad
    |\arg E|\leq\pi-\delta,
    \label{eq:stirlingratio}
\end{equation}
where $H(w)=-w\ln w-(1-w)\ln(1-w)$. The square root is understood on the principal branch. This is the asymptotic behaviour used in~\eqref{eq:ANRall}.

To examine the behaviour near the negative real axis, we instead use the reflection formula,
\begin{equation}
    \ANR(E,w)
    =
    \frac{\pi\sin(\pi E)}
    {\sin(\pi wE)\sin(\pi(1-w)E)}
    \frac{\Gamma(1-E)}
    {\Gamma(1-wE)\Gamma(1-(1-w)E)}.
    \label{eq:ANRreflection}
\end{equation}
In this representation the gamma functions have arguments with positive real parts near the negative real axis, so Stirling's formula can again be applied. In particular, the last factor satisfies
\begin{equation}
    \left|
    \frac{\Gamma(1-E)}
    {\Gamma(1-wE)\Gamma(1-(1-w)E)}
    \right|
    \simeq
    \frac{e^{-H(w)\,\mathrm{Re}\,E}}
    {\sqrt{2\pi w(1-w)|E|}}.
\end{equation}
Meanwhile, the trigonometric factor in~\eqref{eq:ANRreflection} approaches $\mp 2i$ as $\mathrm{Im}\,E\to\pm\infty$. Although it has poles on the negative real axis, it remains bounded along a suitable sequence of large circular arcs passing between these poles. Combining these observations with~\eqref{eq:stirlingratio}, we conclude that
\begin{equation}
    G_w(E)\equiv e^{H(w)E}\ANR(E,w)
    =\mathcal{O}(|E|^{-1/2})
\end{equation}
along such arcs in all directions.

\paragraph{Resonant integrand.}
For the resonant amplitude, it is convenient to use the reflection-form representation~\eqref{eq:ARreflection}. Using $\Gamma(1+z)=z\Gamma(z)$, the gamma-function ratio in that representation can be written in terms of $\ANR$ as
\begin{equation}
    \frac{\Gamma(1+wE)\Gamma((1-w)E)}
    {\Gamma(1+E)}
    =w\,\ANR(E,w).
\end{equation}
Consequently, we have the exact relation
\begin{equation}
    \AR(E,w)
    =
    w\,\ANR(E,w)
    \frac{\sin(\pi wE)}{\sin(\pi E)}.
    \label{eq:AR-ANR-relation}
\end{equation}
The asymptotic behaviour of the sine ratio depends on the sign of $\mathrm{Im}\,E$. Indeed, for large $|E|$,
\begin{equation}
    \frac{\sin(\pi wE)}{\sin(\pi E)}
    \simeq
    \begin{cases}
        e^{i\pi(1-w)E}, & \mathrm{Im}\,E>0,\\[2pt]
        e^{-i\pi(1-w)E}, & \mathrm{Im}\,E<0.
    \end{cases}
\end{equation}
Combining this with~\eqref{eq:stirlingratio}, we obtain
\begin{equation}
    \AR(E,w)
    \simeq
    \sqrt{\frac{2\pi w}{(1-w)E}}
    \begin{cases}
        e^{-\Ht_-(w)E}, & 0<\arg E<\pi,\\[2pt]
        e^{-\Ht_-^*(w)E}, & -\pi<\arg E<0,
    \end{cases}
    \label{eq:ARasym}
\end{equation}
where
\begin{equation}
    \Ht_-(w)=H(w)-i\pi(1-w).
\end{equation}
The asymptotic expressions are understood uniformly in
$\delta\leq|\arg E|\leq\pi-\delta$, for any $\delta>0$.

The change of asymptotic behaviour across the positive real axis, where the resonance poles lie, is a Stokes phenomenon. To determine the region in which the upper-half-plane expression is exponentially suppressed, write
\begin{equation}
    \Ht_-(w)
    =
    |\Ht_-(w)|e^{-i(\frac{\pi}{2}-\chi_w)},
    \qquad
    \chi_w
    =
    \arctan\left(\frac{H(w)}{\pi(1-w)}\right).
\end{equation}
Setting $E=\rho e^{i\phi}$, with $\rho>0$, we find
\begin{equation}
    \left|e^{-\Ht_-(w)E}\right|
    =
    \exp\left[
        -|\Ht_-(w)|\rho\sin(\phi+\chi_w)
    \right].
\end{equation}
Thus the upper-half-plane expression is exponentially suppressed for
\begin{equation}
    0\leq\phi<\pi-\chi_w.
\end{equation}
This determines the critical angle
\begin{equation}
    \theta_c=\pi-\chi_w
    \label{eq:critical-angle}
\end{equation}
used in section~\ref{sec:residuesR}.

Finally, consider the stripped resonant integrand
\begin{equation}
    \Gt_w(E)=e^{\Ht_-(w)E}\AR(E,w).
\end{equation}
It follows from~\eqref{eq:ARasym} that
\begin{equation}
    \Gt_w(E)
    =
    \begin{cases}
        \mathcal{O}(|E|^{-1/2}),
        & 0<\arg E<\pi,\\[2pt]
        \mathcal{O}(|E|^{-1/2})
        e^{2\pi(1-w)\mathrm{Im}\,E},
        & -\pi<\arg E<0.
    \end{cases}
\end{equation}
Hence $\Gt_w(E)$ is $\mathcal{O}(|E|^{-1/2})$ in the upper half-plane and exponentially suppressed in the lower half-plane, away from the real axis.

% ===========================================================================
\section{The Stieltjes transform \texorpdfstring{$K_\alpha$}{K-alpha}}
\label{app:stieltjes}
% ===========================================================================

Let $\mathcal{H}$ be a complex number with $\re\mathcal{H}>0$, and consider
\begin{equation}
    K_\alpha(\eta)=\int_0^\infty dE' \,\frac{E'^{\alpha-1}e^{-\mathcal{H}E'}}{E'-\eta}, \qquad \re \alpha>0.
\end{equation}
For $\eta=-c$ with $c>0$, we use $\frac{1}{E'+c}=\int_0^\infty d\sigma\, e^{-\sigma(E'+c)}$ and perform the $E'$ integral,
\begin{equation}
    K_\alpha(-c)=\int_0^\infty d\sigma \int_0^\infty dE'\ E'^{\alpha-1} e^{-(\mathcal{H}+\sigma)E'}e^{-c \sigma}
    =\Gamma(\alpha)\int_0^\infty d\sigma\, \frac{e^{-c \sigma}}{(\mathcal{H}+\sigma)^\alpha}.
\end{equation}
Substituting $\tau=c(\mathcal{H}+\sigma)$ gives
\begin{equation}
     K_\alpha(-c)=\Gamma(\alpha)\,e^{c\mathcal{H}}\,c^{\alpha-1}\int_{c\mathcal{H}}^{c\mathcal{H}+\infty} d\tau \ \tau^{-\alpha} e^{-\tau}
     =\Gamma(\alpha)\,e^{c\mathcal{H}}\,c^{\alpha-1}\, \Gamma(1-\alpha,c\mathcal{H}),
     \label{eq:Kminusc}
\end{equation}
where the integration contour can be rotated onto the standard one since $\re(c\mathcal{H})>0$. Continuing $c\to-\eta$ yields~\eqref{eq:Kclosed} (with $H\to\mathcal{H}$). For large $|\eta|$, expanding $1/(E'-\eta)$ in powers of $E'/\eta$ gives
\begin{equation}
    K_\alpha(\eta)= -\frac{\Gamma(\alpha)}{\mathcal{H}^\alpha\eta}-\frac{\Gamma(\alpha+1)}{\mathcal{H}^{\alpha+1}\eta^2}+\ldots,
\end{equation}
and for $\re \alpha>1$, $K_\alpha(0)=\int_0^\infty dE'\,E'^{\alpha-2}e^{-\mathcal{H}E'}=\Gamma(\alpha-1)\mathcal{H}^{1-\alpha}$. The discontinuity across the integration path follows from the Sokhotski--Plemelj formula, as stated in the main text.

For real $\mathcal{H}=H(w)>0$, the branch cuts of $(-\eta)^{\alpha-1}$ and of $\Gamma(1-\alpha,-H\eta)$ (principal branches) both lie along $\eta\in[0,\infty)$, and~\eqref{eq:Kclosed} holds throughout the cut plane; this is the case needed in section~\ref{sec:residuesNR}, where $K_\alpha$ is only evaluated on the negative real axis.

For complex $\mathcal{H}=\Ht_-(w)$ and the ray $\psi_\theta$ with $0<\theta<\pi-\chi_w$, the transform~\eqref{eq:StieltjesRay} is analytic in $\mathbb{C}\setminus\psi_\theta$. At the poles $\eta=-m/(1-w)$ on the negative real axis, the integration path can be rotated back onto the positive real axis without crossing any singularity, and~\eqref{eq:Kminusc} applies directly. At the poles $\eta=n$ on the positive real axis, which lie below the ray, $\Kt_\alpha(n)$ is obtained by continuing~\eqref{eq:Kminusc} from the negative real axis through the lower half-plane. Along this path the arguments of $-\eta$ and $-\Ht_-\eta$ vary continuously from $0$ to $\pi$ and from $-(\frac{\pi}{2}-\chi_w)$ to $\frac{\pi}{2}+\chi_w$, respectively, without crossing the principal branch cuts. Hence
\begin{equation}
    \Kt_\alpha(n)=\Gamma(\alpha)\,e^{-n\Ht_-}\,e^{i\pi(\alpha-1)}\,n^{\alpha-1}\,\Gamma\bigl(1-\alpha,-n\Ht_-\bigr),
\end{equation}
with the principal branch of the incomplete gamma function. This is the expression used in~\eqref{eq:JRres}.

% ===========================================================================

% ===========================================================================
\bibliographystyle{JHEP}
\bibliography{biblio.bib}

\end{document}